\documentclass[12pt]{article}
\usepackage[T1]{fontenc}
\usepackage[utf8]{inputenc}
\usepackage[british]{babel}
\usepackage[a4paper,margin=1.1in]{geometry}
\usepackage{amsmath,amssymb,amsthm}
\usepackage{setspace}
\usepackage{natbib}
\setcitestyle{authoryear,round,aysep={},notesep={: }}
\usepackage{titlesec}
\usepackage[hidelinks]{hyperref}

\titleformat{\section}{\normalfont\itshape}{\thesection.}{0.5em}{}
\titlespacing*{\section}{0pt}{1.2\baselineskip}{0.4\baselineskip}

\theoremstyle{plain}
\newtheorem{theorem}{Theorem}
\newtheorem{corollary}{Corollary}
\newtheorem{lemma}{Lemma}

\newcommand{\sq}{\succcurlyeq}
\newcommand{\R}{\mathbb{R}}
\newcommand{\one}{\mathbf{1}}

\begin{document}
\pagestyle{plain}

\begin{center}
{\large An Axiomatic Case for Disjunctive Accounts of Moral Status}

\vspace{1em}
{\normalsize Michele Lombardi\footnote{University of Liverpool Management School, and Department of Economics and Statistics, University of Naples Federico II. Email: \href{mailto:michele.lombardi@liverpool.ac.uk}{michele.lombardi@liverpool.ac.uk}.} \qquad Roberto Veneziani\footnote{School of Economics and Finance, Queen Mary University of London. Email: \href{mailto:r.veneziani@qmul.ac.uk}{r.veneziani@qmul.ac.uk}.}}
\end{center}
 
\vspace{0.6em}

\begin{abstract}
\noindent Beings have moral status by virtue of possessing one or more properties such as sentience or rationality. But status-conferring properties come in bundles and in degrees, based on a range of attributes, and the main approaches in the literature rarely say how a whole profile of attributes fixes how much of the status-conferring properties a being has. This paper studies that question. Given two mild background assumptions, one further consistency condition -- ruling out reversals in our verdicts after certain changes in one of the attributes possessed by beings -- forces a disjunctive structure: a being reaches a given level of status-conferring properties by having a single attribute that suffices on its own, rather than by combining several. Adding a symmetry condition yields the view that the level of a being's status-conferring properties tracks its best attribute. 
\end{abstract}


\section{Introduction}

Most theories of moral status hold that a being's status depends on certain properties, such as sentience, sophisticated cognition, psychological abilities \citep{McMahan2008} or the capacity to engage in mutual accountability by giving and heeding reasons \citep[361]{Buchanan2009}. These \textit{status-conferring properties} are inherently complex and multifaceted. For instance, cognitive sophistication includes logical, linguistic, social and emotional dimensions, while reasons-responsiveness comprises several distinct components. Therefore, any theory of this kind requires a systematic account of \emph{aggregation}: how a profile of distinct attributes, each possessed to varying degrees, determines the extent to which a being possesses a given status-conferring property. Further, in pluralist accounts, which allow more than one property to ground moral status \citep{Floris2021}, one also has to determine how different status-conferring properties combine into an overall index.

This question is in a relevant sense prior to, and more basic than, the primary focus of recent work on moral status and basic equality. That literature examines how status should respond to variations in the \emph{degree} to which a status-conferring property is possessed. Given that human beings possess the relevant attributes to highly unequal degrees, the widespread belief in their moral equality appears puzzling \citep{McMahan2008,Miklosi2022}. Some argue that moral status itself is a matter of degree \citep{Kagan2019};\footnote{For a comprehensive discussion, see \cite{DeGrazia2008} and \cite{Timmer2025}.} others maintain that equal status is based on a range property or a threshold, above which differences in degree are irrelevant \citep{Rawls1971,Carter2011,Christiano2015}. \citet{FlorisTimmerForthcoming} contend that any such threshold is inevitably arbitrary. These approaches treat the status-conferring property as fixed and investigate how status varies with it. In order to answer this question, one needs to address the issue of how several status-conferring properties, or multiple components of one, combine. This is what we focus on. 

This question is rarely posed explicitly, and the implicit answers in the literature vary considerably. References to a being's `overall' cognitive sophistication suggest an additive model, in which strengths in one attribute compensate for weaknesses in another. In contrast, \emph{disjunctive} accounts maintain that full moral status is achieved by possessing any one of several grounds \citep{JaworskaTannenbaum2023}.\footnote{Observe that disjunctive accounts are typically articulated only for a single threshold.} It remains unclear what these accounts imply about degrees, or whether they are grounded in more than the intuitions they seek to capture.

This paper addresses both questions. The main result concerns three conditions on aggregation: Weak Pareto, Continuity, and Persistence. Given the first two, Persistence is equivalent to a simple property, Absorption: combining a being's attributes, attribute by attribute, with those of a being that possesses no greater degree of the status-conferring property never increases that property. According to a standard result in mathematics, this implies that \textit{at every level}, possessing the property to that degree is a disjunction of single-attribute sufficiency conditions.\footnote{Formally, Absorption says that the ranking of profiles is represented by a join-preserving, or \textit{maxitive}, function, and the disjunctive structure follows from a standard result on such functions \citep{Grabisch2009}.} In other words, Theorem \ref{thm:family} and Corollary \ref{cor:rep} \textit{derive} the disjunctive structure from more basic axioms, rather than stipulating it, and they imply that such structure holds \textit{at every level} and not just around a pre-specified threshold defining moral status. 

Introducing a fourth condition, Symmetry, leads to the view that a being possesses the property to the degree of its best attribute. 
Symmetry entails a precise commitment: every attribute, independently, can ground every level of the property. This commitment identifies a specific disjunctive account according to which equal levels of each attribute are equally sufficient by choice of units and rules out monist theories according to which only one attribute matters. 

The conditions considered here originate in social welfare theory. Persistence is the counterpart, for gains rather than losses, of the Weak Harm Principle, a liberal non-interference condition developed by \citet{MariottiVeneziani2009, MariottiVeneziani2013}, \citet{LombardiVeneziani2012} and \citet{LombardiMiyagishimaVeneziani2016}. In that context, such conditions have notably egalitarian or inegalitarian implications for the distribution of well-being among many individuals. However, the distributive aspect disappears when the objects of aggregation are the attributes of a single being.

The rest of the paper is organised as follows. The formal framework and the three main axioms are presented in Section \ref{sec:framework}. The main formal results are derived in Section \ref{sec:results}. Section \ref{sec:disc} introduces Symmetry, characterises the maximax ordering and discusses some implications of our findings and possible objections. Section \ref{sec:concl} concludes. All proofs are in Section \ref{sec:proofs}.

\section{Framework and main properties\label{sec:framework}}

Let $\Pi=\{p_1,\dots, p_m\}$, with $m \geq1$, be a set of status-conferring properties which potentially ground a being's moral status. Standard examples of properties in $\Pi$ in the literature are sentience, sophisticated cognition, psychological abilities, and so on.  In turn, each status-conferring property $p_i$, $i=1,\dots,m$, is ultimately determined by a finite set of distinctive \textit{attributes} $A_i=\{a_1^i,a_2^i, \dots,a_{n_i}^i \}$. For example, if $p_i$ represents sophisticated cognition, then $A_i$ comprises various types of cognitive abilities. The sets $A_i$ are pairwise disjoint. Let $A=\cup_{i=1}^{m} A_i$ be the set of \textit{all} distinctive attributes that determine the status-conferring properties in $\Pi$, with cardinality $n=n_1+n_2+\dots+n_m$. For the sake of notational simplicity, in what follows we shall denote attributes in $A$ using simply the subscript $j=1,\dots,n$. 

Theories of moral status fix $\Pi$ and analyse how different levels of the properties in $\Pi$ determine status.\footnote{The vast majority of accounts focus on a single status-conferring property ($m=1$). Some accounts, however, do combine very different properties -- e.g. cognitive capacities, species membership, special relationships \citep{JaworskaTannenbaum2023}. Our results concern only graded attributes, for which Weak Pareto and Continuity make sense. But, apart from this restriction, our analysis does not depend on any assumptions on the cardinality of $\Pi$.} We ask a different, more basic question. Let $\sigma$ measure the level of a status-conferring property, if $m=1$, or of an aggregator of multiple status-conferring properties, if $m>1$. How do different profiles of attributes determine  $\sigma$? 

We make two important, but arguably mild assumptions. First, we suppose that each attribute in $A$ can be possessed to different degrees, measured on a real scale, so that a being is described by a \emph{profile} $u=(u_1,\dots,u_n)\in \R^n$.\footnote{Our conclusions do not change, and the proofs require only minor adjustments, if the domain is $I^n$ for some open interval $I\subseteq\R$.} Second, we simply assume that profiles can be \textit{compared} in terms of $\sigma$: we do not postulate the existence of a cardinal measure capturing the level of the status-conferring properties. 

Formally, there exists a complete and transitive relation $\sq$ on $\R^n$, where $u\sq v$ means that a being with profile $u$ possesses the status-conferring properties at least to the degree that a being with profile $v$ does. Strict comparison $\succ$ and equivalence $\sim$ are defined as usual. We assume nothing about whether moral status is scalar or binary, nor about how $\sigma$ maps into it. A theory may hold that status increases with $\sigma$ by degrees, or that it shifts at one or more thresholds \citep{FlorisTimmerForthcoming}. In the terms of \citet{Timmer2025}, $\sigma$ is a complex status property derived from several atomic ones. Our question is how it is built. Our conditions concern $\sq$ alone.

For any attribute $j$, number $t$ and profile $u$, $(t,u_{-j})$ is the profile obtained from $u$ by setting attribute $j$ to $t$. We write $u\geq v$ if $u_j\geq v_j$ for every $j$. Finally, $\one=(1,\dots,1)$, so that $t\one$ is the constant profile at level $t$, and $(t,s\one_{-j})$ is the profile with $t$ in attribute $j$ and $s$ in every other attribute.


The first two conditions are standard.

\medskip
\noindent\textsc{Weak Pareto.} If $u_j>v_j$ for every $j=1,\dots,n$, then $u\succ v$.

\medskip
\noindent\textsc{Continuity.} If $u\succ v$, there are neighbourhoods $N(u)$ and $N(v)$ such that $u'\succ v'$ for all $u'\in N(u)$ and $v'\in N(v)$.
\medskip

Weak Pareto says that a being who has more of every attribute has more of $\sigma$. Continuity says that arbitrarily small changes in attributes lead to small changes in the level of status-conferring properties. Continuity is imposed on $\sigma$, not on moral status, so it is compatible with threshold views: small changes in attributes may still produce a jump in status if they carry $\sigma$ across a threshold.

The third condition is borrowed from the literature on liberal non-interference \citep{MariottiVeneziani2009, MariottiVeneziani2013, LombardiVeneziani2012, LombardiMiyagishimaVeneziani2016, Alcantudetal2022}. In our context, it captures a consistency condition in the evaluation of status-conferring properties when a single attribute changes. It embodies the intuition that each attribute carries an independent moral weight, and its impact should therefore be considered independently. 

\medskip
\noindent\textsc{Persistence.} For all profiles $u,v,u',v'$ and every attribute $j$: if $u\succ v$, $u'=(u'_j,u_{-j})$, $v'=(v'_j,v_{-j})$, $u'_j>u_j$, $v'_j>v_j$ and $u'_j>v'_j$, then $v'\nsucc u'$.
\medskip

The rationale is this. Suppose $\sigma$ measures the level of sophisticated cognitive capacities. Suppose that profile $u$ corresponds to a higher level of sophisticated cognition than profile $v$. Now, let both profiles improve in terms of attribute $j$, corresponding to IQ, while everything else stays constant, so that, after the change, IQ is strictly higher at $u'$ than at $v'$. Why should $v'$ now overtake $u'$? This is rather unclear. Profile $v$ represented a strictly lower level of cognitive ability than $u$, IQ has increased but $v'$ still lags behind $u'$ in terms of IQ, and all other attributes are unchanged.

Observe that, taken on its own, Persistence imposes rather weak constraints on $\sq$: the unchanged attributes are not assumed irrelevant, only barred from reversing the direction of a shared, rank-preserving move in a single attribute. Further, Persistence is silent in a large number of cases: when $u \nsucc v$; when the attribute decreases in at least one of the two profiles; when more than one attribute moves; or when $u'_j \ngtr v'_j$. Indeed, several, very different rankings satisfy this property, such as the universal indifference relation, according to which all profiles have the same level of status-conferring properties; the dictatorships and lexical dictatorships, which rank profiles giving absolute precedence to one attribute, or to various attributes lexicographically; and any approach that ranks profiles based on the number of attributes above a given threshold.

What Persistence excludes is compensation across attributes, as in the additive model. Suppose $\sigma$ were measured by the sum of attributes, and compare $u=(10,0)$ with $v=(0,9.5)$: the first being is ahead. Let both improve in attribute 1, to $u'=(12,0)$ and $v'=(11,9.5)$. The second being is still behind in attribute 1, yet it is now ahead overall, because its larger gain in attribute 1 is added to its lead in attribute 2. Persistence denies that a gain can overturn a comparison when it leaves the gainer behind in the very respect in which it gained.

\section{Characterising disjunctivism}\label{sec:results}

For any pair of profiles $u$ and $v$, let $u\vee v$ be their attribute-wise maximum: for every attribute $j$, $(u\vee v)_j=\max\{u_j,v_j\}$. Call \emph{Strict Persistence} the condition obtained from Persistence by replacing its conclusion $v'\nsucc u'$ with $u'\succ v'$, and say that $\sq$ satisfies \emph{Absorption} if $u\sq v$ implies $u\vee v\sim u$. Then:

\begin{theorem}\label{thm:family}
Let $\sq$ satisfy Weak Pareto and Continuity. Then, the following are equivalent:
\begin{enumerate}
\item[(i)] $\sq$ satisfies Persistence;
\item[(ii)] $\sq$ satisfies Strict Persistence;
\item[(iii)] $\sq$ satisfies Absorption.
\end{enumerate}
\end{theorem}

Theorem \ref{thm:family} is our main formal contribution. Given Weak Pareto and Continuity, forbidding overtaking in Persistence already forces the leader to stay \textit{strictly} ahead, and it amounts to this: pooling the attributes embodied in $u$  with those of a profile $v$ that possesses no greater degree of $\sigma$ never increases $\sigma$. 

The equivalence of Persistence and Absorption (which embodies the disjunctive structure of the ranking) is far from obvious. Formally, Absorption implies Persistence without any auxiliary condition (see the remark at the end of the proof of Theorem \ref{thm:family}), but the converse fails: the lexicographic extension of the maximax, for example, satisfies Persistence, but not Absorption.\footnote{The converse fails even under Weak Pareto. To see this, for any $u \in \R^n$, let $\bar{u}$ be the permutation of $u$ such that $\bar{u}_1 \leq \bar{u}_2 \leq \dots \leq \bar{u}_n$. Let $\sq^{LX}$ be defined as follows: for any $u,v \in \R^n$, $u \sim^{LX} v$ if and only if $\bar{u}=\bar{v}$ and $u \succ^{LX} v$ if and only if there exists $1 \leq k \leq n$ such that $\bar{u}_j=\bar{v}_j$ for all $j>k$ and $\bar{u}_k>\bar{v}_k$. The proof that the leximax satisfies Weak Pareto and Persistence can be found in \cite{LombardiVeneziani2012}, where the counterpart of Persistence for infinitely lived societies is called the Individual Benefit Principle. To see that the leximax $\sq^{LX}$ does not satisfy Absorption, consider $u=(10,5)$ and $v=(8,6)$. Clearly, $u \succ^{LX} v$ and $u\vee v = (10,6)\succ^{LX} u$.} Theoretically, Persistence alone is a mild consistency property of the ranking after a single, one-dimensional improvement, while leaving all other attributes unchanged. The property cannot be extended to all remaining attributes by iteration given the weak preference in the consequent of the axiom. Thus, Persistence forces the ethical observer to look at (changes in) each attribute separately giving independent weight to each of them individually. In contrast, Absorption focuses on all of the attributes in two profiles and declares the irrelevance, for the ranking, of \textit{the entire set} of attributes of a profile that possesses no greater degree of $\sigma$. Persistence is thus weak on its own, but strong in combination with Weak Pareto and Continuity.

Given Weak Pareto and Continuity, Absorption says that a functional representation of $\sq$ is \emph{maxitive}, and maxitive functions are well understood: they are exactly the maxima of non-decreasing functions of single arguments \citep{Grabisch2009}. Adapting this to our setting yields:

\begin{corollary}\label{cor:rep}
Let $\sq$ satisfy Weak Pareto and Continuity. Then $\sq$ satisfies Persistence if and only if there are $n$ non-decreasing functions $f_j:\R\to[-\infty,\infty)$, one for each attribute, such that $u\sq v$ if and only if $\max_j f_j(u_j)\geq\max_j f_j(v_j)$.
\end{corollary}

The representation in Corollary \ref{cor:rep} has a direct reading in terms of sufficiency conditions. Fix any profile $w$ and let $\lambda=\max_j f_j(w_j)$. For each attribute $j$, let $T_j(w)=\{t:f_j(t)\geq \lambda\}$, an upward-closed set of levels of $j$, possibly empty. Then
\[
u\sq w \quad\text{if and only if}\quad u_j\in T_j(w)\ \text{for some } j\in A.
\]
To possess $\sigma$ at least to the degree that $w$ does is to reach, in \emph{some} attribute, a level that suffices on its own. Thus, the disjunctive structure of the ranking holds at every level of $\sigma$, not only at a privileged threshold. In particular, if moral status is conferred by possessing $\sigma$ to at least some degree, then any such threshold is a disjunction of single-attribute thresholds. 

\section{Disjunctivism, monism and breadth}\label{sec:disc}

\emph{Symmetry and monism.} The functions $f_j$ in Corollary \ref{cor:rep} need not share a range. If every value of the function for attribute 1 exceeds every value of the function for attribute 2, attribute 2 never affects a comparison and $\sq$ ranks by attribute 1 alone; so Corollary \ref{cor:rep} contains monism, where one attribute is decisive, as a limiting case of disjunctivism. Intermediate positions let an attribute suffice for lower levels of $\sigma$ but cap it below higher ones. \citeauthor{Floris2021}'s \citeyearpar{Floris2021} pluralism illustrates this: both the capacity for moral personality and its potential ground status, the potential a lower status than the actual capacity.

In order to rule out monism, and characterise a fully disjunctive approach, we impose a condition that is partly a convention about the measurement of attributes and partly a substantive claim.

\medskip
\noindent\textsc{Symmetry.} For every permutation $\pi$ of $A$ and every profile $u$, $u\sim(u_{\pi(1)},\dots,u_{\pi(n)})$.
\medskip

In our context, Symmetry says that attributes can be measured on scales on which permuting the levels of different attributes leaves $\sigma$ unchanged. 

Let $u\succcurlyeq^{MX}v$ if and only if $\max_j u_j\geq\max_j v_j$. This is the \emph{maximax} ordering: a being possesses $\sigma$ to the degree of its best attribute. The next result provides a characterisation of $\succcurlyeq^{MX}$.

\begin{corollary}\label{cor:maximax}
$\sq$ satisfies Weak Pareto, Continuity, Persistence, and Symmetry if and only if $\sq\,=\,\succcurlyeq^{MX}$.
\end{corollary}

Formally, Corollary \ref{cor:maximax} is not new. \citet[Theorem 3]{LombardiMiyagishimaVeneziani2016} characterise the maximin ordering of well-being profiles by Anonymity, Weak Pareto, Continuity, and the Weak Harm Principle; mapping $u$ to $-u$ and reversing the order turns that result into Corollary \ref{cor:maximax}, with Anonymity becoming Symmetry and the Weak Harm Principle becoming Persistence. 

Theoretically, however, together with Theorem \ref{thm:family}, Corollary \ref{cor:maximax} has an important implication as it locates the disjunctivism--monism dispute entirely in Symmetry. Weak Pareto, Continuity and Persistence already fix the disjunctive structure; Symmetry settles only \emph{which} disjunctive view one holds. Part of what it asks is convention: where the $f_j$ are strictly increasing with a common range, rescaling each attribute by its own $f_j$ makes equal levels equally sufficient by choice of units. The substantive part is that no attribute is capped -- each attribute alone grounds every level of $\sigma$; where one caps out, Symmetry fails and the account slides toward `capped' pluralism and, in the limit, monism. What looks like a disagreement about the grounds of status thus comes down to whether some attributes are capped below the top.

This issue is relevant to the arbitrariness objection regarding thresholds for moral status: a being just below a threshold differs only marginally from one just above it \citep{FlorisTimmerForthcoming}. According to Corollary \ref{cor:rep}, a threshold on $\sigma$ corresponds to a set of single-attribute thresholds: the level of $\sigma$ is determined individually by any of the attributes and therefore any of the attributes may lead $\sigma$ to cross a threshold. In the absence of Symmetry, their relative positions introduce an additional potential source of arbitrariness. Symmetry does not remove this concern, but it locates it in a single place: calibrating scales so that equal levels are equally sufficient. Thus, there exists a single level for all attributes that leads the threshold of $\sigma$ to be crossed. Once this calibration is achieved, a single threshold applies to all attributes, and any response to the one-dimensional objection, including Floris and Timmer's argument that arbitrary thresholds should only indicate moderate shifts in status, remains applicable.

\emph{The breadth objection.} Corollary \ref{cor:maximax} implies that a being excelling in a single attribute while having negligible levels of all others possesses more of $\sigma$ than a being that is slightly less excellent in every attribute. This implication may appear implausible, as it seems intuitive that we should also consider breadth.

This objection conflates two things a being's attributes fix. The first is its \emph{status}: whether, and how, the being must be considered for its own sake -- one whose suffering matters, or to whom justification is owed. The second is its \emph{stakes}: how favourably or unfavourably a situation can turn out for it. The distinction tracks \citeauthor{DeGrazia2008}'s \citeyearpar{DeGrazia2008} contrast between an `unequal consideration' model, on which like interests carry different weight, and an `unequal interests' model, on which beings are considered equally but some have more at stake. \citet{Timmer2025} likewise separates the weight of the reason to protect a being from the size of its bundle of interests, and on \citeauthor{Kagan2019}'s \citeyearpar{Kagan2019} view both matter. Breadth plainly affects stakes: more attributes mean more interests and more ways to be harmed or benefited, and a harm destroying several attributes is worse than one destroying a single attribute. Whether breadth should also affect status is the real question. Two considerations say it should not.

The first is that counting breadth in status double-counts it. Compare a being with profile $(9,9,9)$ and one with $(10,0,0)$, where $0$ stands for a negligible level, both facing the loss of all their attributes. The first stands to lose far more -- which any plausible account grants. If breadth also raised status, each unit of that larger loss would carry extra weight, so having many attributes would tell twice: once through the size of the loss, once through the weight on it. Such double counting is not inconsistent, but it needs a justification the objection does not supply. Once breadth is registered in stakes, the sense that the broader being matters more is already captured, without invoking status.

The second consideration concerns the nature of status. Status-conferring properties are significant because they make certain forms of regard appropriate. For instance, a being capable of suffering merits concern for its own sake, while a being capable of responding to reasons should be offered reasons. \citet{Christiano2015} makes a similar point: rationality makes it fitting not to treat a being merely as a means, regardless of its degree. What matters is thus whether a being reaches a given level of sophisticated cognition, not in how many ways it does so. Having a whole range of cognitive abilities at a relatively low, elementary level arguably does not aggregate up to sophisticated cognition, no matter how many such abilities there are. This is exactly the intuition captured by Absorption, and it applies at every level of $\sigma$.

The disjunctive structure also bears on basic equality. Many hold that equal status rests on a range property: all beings within a specified range count equally, whatever their position in it (\citealp[508--9]{Rawls1971}; \citealp{Carter2011}). If the range is a threshold on $\sigma$, Corollary \ref{cor:rep} makes it disjunctive -- a being enters the range by reaching a sufficient level in some attribute. Highly uneven profiles, strong in some attributes and impaired in others, then fall inside it as securely as even ones, as most egalitarians want. 

\section{Conclusion \label{sec:concl}}

Disjunctive accounts of moral status are usually defended by appeal to cases. We have provided a formal description of their logical structure by deriving the first axiomatic characterisation of disjunctivism in the literature on moral status. Given Weak Pareto and Continuity, Persistence -- a condition that is weak on its own, but strong in this combination -- forces a disjunctive structure at every level of $\sigma$. We have also identified a fourth property, Symmetry, which normalises the scales on which attributes are measured and requires that no attribute be capped, and thereby makes an account fully disjunctive rather than monist. 

We believe that disjunctivism is rather intuitive, at least when certain status-conferring properties are considered, and that the conditions above make a case for it. But our study is also analytical: it unpacks the logical constituents of one of the main contenders in the literature on moral status, an exercise that is informative also for proponents of alternative approaches.  

Indeed, our analysis offers a map for those who disagree: given that Weak Pareto and Continuity are rather standard, and difficult to object to, denying the disjunctive structure requires denying Persistence, with Theorem \ref{thm:family} specifying the precise implications. Given the equivalence of (i) and (iii), rejecting Persistence while maintaining Weak Pareto and Continuity entails accepting that combining a profile with one that possesses no greater degree of $\sigma$ can actually increase $\sigma$. In this scenario, the status-conferring property becomes \textit{synergistic}: for some profiles, no single attribute determines the level of $\sigma$. The clearest instance is conjunctivism, on which status requires several attributes together, so that $\sigma$ behaves like a minimum: two beings, each highly developed in one attribute and barely developed in another, fall short alone, yet their pooled profile clears the threshold. Our theorem locates this view rather than refuting it and invites a deeper, formal investigation of its axiomatic structure.


\section{Proofs}\label{sec:proofs}

Throughout, $\sq$ satisfies Weak Pareto and Continuity. By Continuity, $\succ$ is open in $\R^n \times \R^n$. Since $\sq$ is complete, the complement of $\{(x,y):x\sq y\}$ is $\{(x,y):y\succ x\}$, which is therefore open, so $\sq$ is closed in $\R^n\times \R^n$. Together with Weak Pareto, this gives \emph{monotonicity}: $u\geq v$ implies $u\sq v$, because $u+\varepsilon\one\succ v$ for all $\varepsilon>0$.

By Continuity, $\sq$ has a continuous functional representation \citep{Debreu1954}. For the sake of completeness, we show how Weak Pareto and closedness yield a representation directly. For each $u$, let $U(u)=\inf\{t:t\one\sq u\}$. By Weak Pareto, the set is non-empty and bounded below, and by monotonicity it is upward closed. Closedness then gives $U(u)\one\sq u$. Since $u\succ t\one$ for every $t<U(u)$, closedness also gives $u\sq U(u)\one$. So, every profile is equivalent to the constant profile at level $U(u)$, and by Weak Pareto on constant profiles, $u\sq v$ if and only if $U(u)\geq U(v)$.

\begin{lemma}\label{lem:G}
Under Persistence, if $u\succ v$ and $u_j\geq v_j$, then $u\sq(u_j,v_{-j})$.
\end{lemma}

\begin{proof}
Fix $s>u_j$. As $u_j\geq v_j$, the interval $(v_j,s)$ is non-empty; take $t$ in it. The profiles $u'=(s,u_{-j})$ and $v'=(t,v_{-j})$ satisfy the hypotheses of Persistence, since $u\succ v$, $s>u_j$, $t>v_j$ and $s>t$; hence $(s,u_{-j})\sq(t,v_{-j})$. Letting $t\to s$, closedness gives $(s,u_{-j})\sq(s,v_{-j})$ for every $s>u_j$. Letting $s\to u_j$, closedness again gives $u\sq(u_j,v_{-j})$.
\end{proof}

\begin{lemma}\label{lem:rep}
Under Absorption, there are non-decreasing $f_j:\R\to[-\infty,\infty)$ such that $U(u)=\max_j f_j(u_j)$ for all $u$.
\end{lemma}

\begin{proof}
This is the standard representation of maxitive functions \citep{Grabisch2009}; since $\R^n$ has no least element, we give the argument in our setting. Given $a,b$, suppose by completeness that $a\sq b$. Absorption gives $a\vee b\sim a$, so $U(a\vee b)=\max\{U(a),U(b)\}$, and by induction $U$ of a finite join is the maximum of the $U$-values. Fix $u$ and $r$ with $-r\leq\min_j u_j$. Then, $u=\bigvee_j(u_j,-r\one_{-j})$, and so $U(u)=\max_j U(u_j,-r\one_{-j})$. By monotonicity, each term is non-increasing in $r$, so $f_j(t)=\lim_{r\to\infty}U(t,-r\one_{-j})$ exists in $[-\infty,\infty)$, and $f_j$ is non-decreasing since $U(t,-r\one_{-j})\leq U(t',-r\one_{-j})$ whenever $t\leq t'$. As the maximum of finitely many terms commutes with limits, we have that $U(u)=\max_j f_j(u_j)$. This maximum is finite because $U(u)$ is.
\end{proof}

\emph{Proof of Theorem \ref{thm:family}.} (ii)$\Rightarrow$(i) is immediate.

(i)$\Rightarrow$(iii). Let $u\sq v$. Since $u\vee v\geq u$, monotonicity gives $u\vee v\sq u$, so it suffices to show $u\sq u\vee v$. The idea is to raise $v$, one attribute at a time, to the level of $u$ wherever $u$ is higher, using Lemma \ref{lem:G} at each step. Because Lemma \ref{lem:G} requires a strict comparison, each step first lowers every attribute by a small amount.

Fix $\varepsilon>0$. Define profiles $w^0,\dots,w^n$ recursively by $w^0=v$ and, for $k=1,\dots,n$,
\[
w^k_k=\max\{u_k,\,w^{k-1}_k-\varepsilon\},\qquad w^k_j=w^{k-1}_j-\varepsilon\ \text{ for } j\neq k.
\]
That is, $w^k$ is obtained from $w^{k-1}$ by lowering every attribute by $\varepsilon$ and then raising attribute $k$ to $u_k$ if $u_k$ is higher. Unwinding the recursion,
\[
w^k_j=\begin{cases}\max\{u_j,\,v_j-j\varepsilon\}-(k-j)\varepsilon & \text{if } j\leq k,\\ v_j-k\varepsilon & \text{if } j>k.\end{cases}
\]
In particular, $w^n_j\geq\max\{u_j,v_j\}-n\varepsilon$ for every $j$, so $w^n\geq u\vee v-n\varepsilon\one$.

We show by induction that $u\sq w^k$ for every $k$. For $k=0$, this holds by assumption. Suppose $u\sq w^{k-1}$, and let $z=w^{k-1}-\varepsilon\one$. By Weak Pareto, $w^{k-1}\succ z$, so $u\succ z$, by transitivity. If $u_k\geq z_k$, then $w^k=(u_k,z_{-k})$, and $u\sq w^k$ by Lemma \ref{lem:G}, applied with $j=k$. If $u_k<z_k$, then $w^k=z$, and $u\sq w^k$ because $u\succ z$.

By monotonicity and transitivity, $u\sq w^n\sq u\vee v-n\varepsilon\one$. Since this holds for every $\varepsilon>0$, and $u\vee v-n\varepsilon\one\to u\vee v$ as $\varepsilon\to0$, it follows from closedness that $u\sq u\vee v$. Hence, $u\vee v\sim u$.

(iii)$\Rightarrow$(ii). Let $u\succ v$ and let $u'=(s,u_{-j})$ and $v'=(t,v_{-j})$ with $s>u_j$, $t>v_j$ and $s>t$. We show $u'\succ v'$. Let $\delta=(s-t)/2>0$, choose $\ell$ with $\ell<v_q$ and $\ell<u_q-\delta$ for every $q$, and let $c=(t,\ell\one_{-j})$. Then $v\vee c=v'$: in attribute $j$, $\max\{v_j,t\}=t$ because $t>v_j$, and in every other attribute $q$, $\max\{v_q,\ell\}=v_q$ because $\ell<v_q$. Moreover, $u'-\delta\one$ exceeds $c$ in every attribute since in attribute $j$, $s-\delta=(s+t)/2>t$, and elsewhere $u_q-\delta>\ell$. Finally, $u'\geq u$, so $u'\sq u$, by monotonicity. By completeness, either $v\sq c$ or $c\succ v$.

If $v\sq c$, Absorption applied to $v$ and $c$ gives $v'=v\vee c\sim v$. Then $u'\sq u\succ v\sim v'$, so $u'\succ v'$, by transitivity.

If $c\succ v$, Absorption applied to $c$ and $v$ gives $v'=c\vee v\sim c$. Assume, to the contrary, that  $v'\sq u'$, and hence $c\sq u'$. Since $u'-\delta\one$ exceeds $c$ in every attribute, Weak Pareto gives $u'-\delta\one\succ c$, so $u'-\delta\one\succ u'$, by transitivity. But Weak Pareto also gives $u'\succ u'-\delta\one$, a contradiction. Hence $u'\succ v'$.

\emph{Remark.} The implication from Absorption to Persistence requires neither Weak Pareto nor Continuity. Absorption alone implies monotonicity: if $u\geq v$ and $v\succ u$, Absorption gives $u=v\vee u\sim v$, a contradiction. The first case above is then unchanged, and in the second case $u'\geq c$ gives $u'\sq c\sim v'$. In both cases, $v'\nsucc u'$. \hfill$\blacksquare$
\medskip

\emph{Proof of Corollary \ref{cor:rep}.} Necessity follows from Theorem \ref{thm:family} and Lemma \ref{lem:rep}. Conversely, if $F(u)=\max_j f_j(u_j)$ represents $\sq$ with each $f_j$ non-decreasing, then $F(u\vee v)=\max\{F(u),F(v)\}$, so Absorption holds and Theorem \ref{thm:family} applies. \hfill$\blacksquare$
\medskip

\emph{Proof of Corollary \ref{cor:maximax}.} The Maximax ordering $\sq^{MX}$ satisfies Absorption, because $\max_j(u\vee v)_j=\max\{\max_j u_j,\max_j v_j\}$. 
Hence, $\sq^{MX}$ satisfies Persistence by Theorem \ref{thm:family}, and it clearly satisfies Weak Pareto, Continuity and Symmetry. Conversely, suppose $\sq$ satisfies the four conditions. By Theorem \ref{thm:family}, it satisfies Absorption. Fix $u$, let $M=\max_j u_j$, attained at attribute $j_0$, choose $\ell<\min_j u_j$, and for each $j$ let $e^j=(M,\ell\one_{-j})$, the profile with $M$ in attribute $j$ and $\ell$ elsewhere. For each $j$, $e^j$ is obtained from $e^{j_0}$ by the permutation that swaps attributes $j$ and $j_0$, so $e^j\sim e^{j_0}$, by Symmetry. Let $H_k=e^1\vee\dots\vee e^k$. We show by induction that $H_k\sim e^{j_0}$. For $k=1$, $H_1=e^1\sim e^{j_0}$. If $H_{k-1}\sim e^{j_0}$, then $H_{k-1}\sim e^k$, so $H_{k-1}\sq e^k$. Absorption implies $H_k=H_{k-1}\vee e^k\sim H_{k-1}\sim e^{j_0}$. Since every attribute of $H_n$ equals $\max\{M,\ell\}=M$, $H_n=M\one$, and so $M\one\sim e^{j_0}$. Now $e^{j_0}\leq u$, because $e^{j_0}$ has $M=u_{j_0}$ in attribute $j_0$ and $\ell<u_q$ elsewhere; and $u\leq M\one$, because $u_q\leq M$ for every $q$. Monotonicity gives $M\one\sq u\sq e^{j_0}\sim M\one$, hence $u\sim M\one$.

Thus every profile $u$ is equivalent to the constant profile at its best level, $(\max_j u_j)\one$. Take any $u$ and $v$, with $M_u=\max_j u_j$ and $M_v=\max_j v_j$. If $M_u\geq M_v$, then $M_u\one\geq M_v\one$, so $u\sim M_u\one\sq M_v\one\sim v$ by monotonicity. If $M_u<M_v$, Weak Pareto gives $M_v\one\succ M_u\one$, so $v\succ u$. Hence $u\sq v$ if and only if $\max_j u_j\geq\max_j v_j$, that is, $\sq\,=\,\succcurlyeq^{MX}$. \hfill$\blacksquare$


\end{document}